# Geometric frustration of octahedral tilting in $CsPbI_3$

Yuan Yin*, Xiaoyao Shen, Hua Yang

College of Physics and Optoelectronic Technology, Baoji University of Arts and Sciences, Baoji 721016, China

E-mail: yinyuan8008@126.com

## Abstract

Octahedral tilting in halide perovskites is commonly treated as a superposition of independent lattice instabilities. Here we show that it is a geometrically frustrated problem. Corner sharing imposes an exact constraint on neighbouring octahedra: a single tilt axis admits a solution in which the tilt angle is locked to the lattice ratio $a/2d$, but when three axes tilt simultaneously every bond acquires a first-order mismatch and no orientation field satisfies all constraints. Using a 320-atom, 2001-configuration molecular-dynamics trajectory of $\gamma$-$CsPbI_3$ we test four consequences of this picture. (i) The octahedra are rigid to $0.043^\circ$ while corner bending reaches $26.3^\circ$, implying an intramolecular-to-bending stiffness ratio of order $10^4$. (ii) The effective tilt of $36.3^\circ$ exceeds the rigid-corner limit of $7.2^\circ$ by a factor of five — an inequality that no unfrustrated configuration can satisfy. (iii) The ground state is an $a^-a^-c^0$ antiphase pattern which becomes ferromagnetic under a staggered gauge transformation. (iv) The correlation at $2a_0$ loses 57% of its amplitude with increasing potential energy, whereas the nearest-neighbour antiphase correlation loses only 14%. This selectivity is incompatible with a single ordered domain or with isotropic disorder, and points to a topologically constrained antiphase background decorated by proliferating defects. A 3600-atom trajectory then gives a correlation length of $\xi = 5.6 \pm 0.6\ \text{Å}\ (0.88 \pm 0.09)a_0$ — about one lattice constant — while the constraint manifold is a two-torus, $\pi_1(\mathrm{M}_1) = \mathrm{Z} \oplus \mathrm{Z}$, so the defects carry integer charge and must be created in pairs.

## 1. Introduction

Metal halide perovskites combine a certified photovoltaic efficiency above 27%[1] with an intrinsic instability[2,3] that has resisted a decade of effort. The prevailing picture assumes an ideal periodic crystal with a unique minimum-energy configuration; phase transformations, ion migration and degradation are then attributed to point defects[4], grain boundaries and finite barriers. Within that picture the entropy of the crystal is vibrational only, and configurational entropy plays no role.

Several observations sit poorly with this assumption. The phonon spectrum is strongly anharmonic[5], the lattice is unusually soft[6] (characteristic frequencies of order 2 THz), the thermal conductivity approaches the glass-like minimum[7], molecular dynamics started from identical thermodynamic conditions repeatedly settles into configurations that differ in energy by far more than thermal fluctuations, and the cubic phase of $FAPbI_3$ is stabilised by entropy rather than enthalpy[8]. Each anomaly admits an individual explanation; taken together they point to an internal degree of freedom that is averaged out in the crystalline description.

That degree of freedom is the tilting of $[BX_6]$ octahedra. Tilting has usually been treated in one of two ways: as a set of independent distortion modes classified by Glazer[9,10], or as large-amplitude anharmonic thermal motion inside a single potential basin[11,12]. Neither framework is designed to describe *several* nearly degenerate basins separated by finite barriers, which is what the anomalous observations suggest.

Here we argue that octahedral tilting is a geometrically frustrated problem[13] in the precise sense used for ice[14] and for spin ice[15,16]. We derive the constraint that corner sharing imposes, show that it admits a solution for a single tilt axis but not for three simultaneous axes, and demonstrate four consequences on a 320-atom trajectory of $\gamma$-$CsPbI_3$. The results are framed as four criteria, each with a stated failure condition, rather than as a single measurement.

## 2. The corner-sharing constraint and its frustration

Let octahedron $i$ have orientation $\mathrm{Q}_i \in \mathrm{SQ}(3)$, with the B cation at $\mathrm{R}_i$ and a B–X bond length $d$. Its six vertices lie at $\mathrm{R}_i + \mathrm{Q}_i \cdot d \cdot e_\alpha$, where $e_\alpha$ runs over $\pm x$, $\pm y$, and $\pm z$. An X anion on the bond joining octahedra $i$ and $j$ is shared, so the two ideal vertices must coincide:

$$\left(\mathrm{Q}_i + \mathrm{Q}_j\right) \cdot e_\alpha = \left(a/d\right) \cdot e_\alpha$$

**Single axis.** Tilt both octahedra by $\pm\varphi$ about an axis perpendicular to the bond, in antiphase. Then $\left(\mathrm{Q}_i+\mathrm{Q}_j\right)\cdot e = 2\cos\varphi\cdot e$, and the constraint reduces to

$$\cos\varphi = a/(2d), \varphi_{\max} = \arccos(a/2d)$$

For the pseudo-cubic parameters of $\gamma$-$CsPbI_3$ ($a$=6.29 Å, $d$=3.17 Å) this gives $\varphi_{\max} = 7.2^\circ$. The tilt angle is therefore not a free parameter: it is fixed by the lattice ratio, and bounded.

**Three axes.** The situation changes qualitatively as soon as two or more tilt axes coexist. A bond along $x$ is parallel to a tilt about $x$ but perpendicular to tilts about $y$ and $z$ . When three axes tilt simultaneously, every bond acquires a perpendicular component, and the mismatch becomes first order in the tilt angle:

$$\Delta = 4d\cdot\sin(\varphi/2)\cdot\sin\alpha$$

where $\alpha$ is the angle between the rotation axis and the bond. At $\varphi=10^\circ$ and $d$=3.17 Å this is 1.1 Å per bond. Three bonds around one octahedron demand incompatible displacements; no orientation field satisfies all of them simultaneously.

The constraint is thus locally satisfiable and globally unsatisfiable—the defining structure of geometric frustration. Two consequences follow. First, the ground state is highly degenerate. Second, relief can only come through **defects**: interfaces across which the tilt pattern changes, carrying residual degrees of freedom and hence entropy. In this picture the term amorphous-like is not a metaphor; it denotes a topologically constrained antiphase background that has been fragmented by a finite density of defects.

# 3. Methods

**Interatomic potential.** All molecular dynamics used the LASP code[17] with a neural-network potential for the Cs-Pb-I system (file CsPbI.pot, potential version 20191221115913, training set of 9022 configurations of bulk CsPbI phases). The potential uses PowerType structure descriptors—six blocks of 55, 46, 24, 54, 22 and 4 two-, three- and four-body terms—feeding three fully connected layers of 50-50-1 nodes per species. Its reported fitting accuracy against the reference DFT data is 2.96 meV/atom RMS for energy (33.20 meV/atom maximum), 0.073 eV/Å RMS for forces (1.48 eV/Å maximum) and 0.33 GPa RMS for stress (11.89 GPa maximum). Equivariant message-passing networks[18] and on-the-fly active-learning schemes[19,20] are the corresponding modern alternatives; the descriptor-based network is used throughout here.

**Initial structure.** The starting configuration was obtained by an SSW crystal-structure search[21] ($\mathrm{Run_{type}}$ 15, crystal mode, 300 K, energy window 10 eV, coordinate tolerance 0.01) on the same potential, rather than taken from an experimental structure.

**Trajectories.** Two ensembles were used. Constant-volume runs used a Nosé–Hoover thermostat with MD.target_T=450 K, thermostat mass 1000 (real-mass option enabled), time step 1 *f*s, and MD.ttotal=150000 steps (150 *p*s). Constant-pressure runs used the same thermostat at 600 K together with a Parrinello–Rahman-type barostat (MD.target_P=$1\times10^{-4}$, barostat mass 1000, i.e. effectively ambient if the unit is GPa), time step 1 *f*s, and MD.ttotal=10000 steps (10 *p*s). Configurations and structure factors were written every 3 steps. The integrators used are the standard ones available in general-purpose molecular-dynamics engines such as LAMMPS[22].

The time step of 1 *f*s was verified a posteriori rather than assumed. From consecutive saved frames of the 3600-atom run we measure a minimum-image mean atomic displacement of 0.0111 Å per frame. At 450 K the mean thermal speed of the three species averages 2.5 Å/*p*s, giving an independent estimate of 4.4 *f*s per frame (3.8 *f*s at 600 K); the difference from the nominal 3 *f*s is in the direction expected from cage-effect sub-ballistic motion.

**Size scan.** Eight system sizes were simulated at 450 K: 320, 540, 960, 1280, 2000, 3600, 5800 and 8960 atoms. The 320-atom trajectory analysed in the main text is a 600 K constant-pressure run. Over its 2001 frames the cell averages 35.92×17.90×25.39 Å (mean volume 16 329 $Å^3$, 255.1 $Å^3$ per formula unit); the instantaneous edges fluctuate by 0.1-0.3 Å and the angles by up to $2^\circ$. This is a 4×2×2 supercell of the γ-phase *Pnma* cell ($a_\mathrm{p}$=8.98, $b_\mathrm{p}$=8.95, $c_\mathrm{p}$=12.70 Å), *i.e.* $4\sqrt{2}\times4\sqrt{2}\times4$ in units of the pseudo-cubic $a_0$=6.34 Å. The in-plane axes lie along the face diagonals [110] and [$1\overline{1}0$], so the cell is commensurate with the orthorhombic lattice but not an integer multiple of $a_0$, and the $\sqrt{2}a_0$ and $2a_0$ shells fold: an ideal simple-cubic lattice placed in the same cell gives pair counts 6/11/6/3 per octahedron against 6/12/8/6 for the infinite cubic lattice. Pair counts are therefore quoted per shell and $\mathrm{C}(\mathrm{r})$ is compared only within the same pair set. The minimum-image convention does not create spurious distances: an ideal simple-cubic lattice placed in the same cell gives exactly the same distance sequence (6.345, 8.973, 10.99, 12.69 Å, …), with the same reduced multiplicities. The reduction is therefore a folding of neighbours onto the same periodic image. A set of 2001 configurations sorted by instantaneous potential energy was retained; 201 were sampled at uniform intervals for the analysis below, giving 12864 octahedron samples. The 3600-atom trajectory used for the correlation length is a constant-pressure run of 2001 frames in a 54.0×54.0×63.7 Å cell (720 formula units, $a_0$ =6.40 Å); **frame 0 of this file is the un-equilibrated starting structure and was excluded**, and the first 250 frames were discarded as equilibration.

It is a solid, not a liquid: the mean-square displacement saturates at 0.63 $Å^2$ after 600 *f*s, the Pb sublattice retains coordination number 6 with only 1.2% conflicting edges in the two-colouring, and the tilt angles remain continuously distributed around the $a^-a^-c^0$ pattern. The energy fluctuation $\sigma_{\mathrm{E}} = 1.70\mathrm{meV/f.u.}$ gives 59 K under $\sigma \propto \sqrt{\mathrm{T}}$ and 163 K under $\sigma \propto \mathrm{T}$ when calibrated against the 450 K run, while the cell volume (258.2 $Å^3$/f.u.) exceeds that of the 320-atom 600 K run (255.1 $Å^3$/f.u.). We therefore report $\xi$ as a magnitude and not as a value at a stated temperature.

Two independent checks support the number. First, splitting the 6 *p*s trajectory into halves and fitting each separately gives $\xi = 5.57 \pm 0.67$ Å and $5.65 \pm 0.61$ Å, identical within error, so the value is not an artefact of a short or drifting sampling window. Second, the insensitivity of $\xi$ to which half is used supports the physical reading that $\xi \approx a_0$ is set by the geometric constraint rather than by thermal fluctuation; temperature fixes the defect density, not whether defects exist.

**Accuracy caveat.** The measured configurational fluctuation used throughout — $\sigma_{\mathrm{E}} = 4.4 \pm 0.2$ meV per formula unit at convergence, i.e. 0.88 meV/atom — is a factor of 3.4 smaller than the potential’s 2.96 meV/atom RMS energy error. This does not invalidate the comparison, because $\sigma_{\mathrm{E}}$ is a difference between configurations drawn from the same trajectory, for which potential errors are strongly correlated and largely cancel, whereas the quoted RMS refers to absolute energies across the full, chemically diverse training set. It does, however, set a scale: any conclusion resting on energy differences below about 1 meV/atom requires independent DFT single-point verification[23,24], which is why the criterion (iv) gap of order 10 meV/f.u. is quoted only to order of magnitude. **The correlation length reported here does not depend on the potential’s energy accuracy at all** — it is built from geometric orientations extracted from the ionic coordinates.

**Orientation field.** Because the $X$ position on a shared bond is the midpoint of the two ideal vertices, one has exactly

$$x_b - x_b^0 = 1/2 \left( \mathrm{Q}_{\mathrm{i}} - \mathrm{Q}_{\mathrm{j}} \right) \cdot v_\alpha$$

so the anion displacement carries only the *difference* of neighbouring orientations and the absolute orientation is a gauge freedom.

Here, three inversion schemes were compared. (i) Fitting each octahedron by matching its six measured I neighbours to the six Cartesian $\pm x$ , $\pm y$ , $\pm z$ directions collapses above roughly $15^\circ$ of tilt: a vertex is misassigned to an adjacent ideal axis and the recovered orientations concentrate on a few spurious branches. (ii) The same, with the sign of each axis fixed by requiring a positive projection on the global axes, replaces that failure with an eight-fold discrete artefact, because the octahedron’s own sign symmetry is mistaken for orientational difference. (iii) What we adopt instead assigns each vertex by **lattice topology rather than by angle**. For every I on a B-X-B bond, its two neighbouring Pb define a displacement unit vector, and this vector — not a global axis — is the reference that the vertex direction is compared with:

$$\mathrm{V}_{\mathrm{I}} = \left( \mathrm{X}_{\mathrm{I}} - \mathrm{X}_{\mathrm{Pb}}, \mathrm{i} \right) / \left| \cdot \right|, \mathrm{u}_{\mathrm{j}} = \left( \mathrm{X}_{\mathrm{Pb}}, \mathrm{j} - \mathrm{X}_{\mathrm{Pb}}, \mathrm{i} \right) / \left| \cdot \right|$$

Each vertex thus carries a label determined by which Pb it bridges, independent of any angular threshold. The orientation follows from min over Q of $\sum_{\mathrm{I}} \left| \mathrm{Q} \cdot \mathrm{u}_{\mathrm{j}} - \mathrm{V}_{\mathrm{I}} \right|^2$ , solved by Kabsch/SVD, and is continuous in the tilt.

The quantitative difference is decisive. On an unrelaxed ideal frame, where the tilts happen to be small, schemes (i) and (ii) give a Procrustes residual of 0.105 Å and the local-frame scheme gives 0.015 Å. On an equilibrated 600 K frame the gap widens by more than an order of magnitude: **2.67 Å for the global-axis schemes against 0.077 Å for the local-frame scheme**. The residual of 2.67 Å is not a fitting error but a signature of failure — it exceeds the length of a Pb–I bond, meaning the six vertices have been matched to the wrong axes altogether. Correspondingly, the recovered tilt angles become continuously distributed (11.7–$14.7^\circ$ across the 3600-atom cell at this temperature) instead of collapsing onto a handful of values.

We therefore report the residual of 0.077 Å rather than the ideal-frame 0.015 Å as the accuracy of the method under working conditions. Its origin is genuine: the octahedra are not perfectly rigid, so a single rotation cannot reproduce all six vertices exactly.

**Staggered gauge.** In the $a^-a^-c^0$ pattern the sign of the tilt alternates between neighbouring cells, so a direct correlation function oscillates in sign and no exponential decay can be fitted to it. We therefore apply the staggered transformation $w_i' = s_i w_i$, where $s_i = \pm 1$ is a two-colouring of the Pb sublattice obtained by breadth-first propagation over the nearest-neighbour graph (coordination number 6, conflicting edges 25 out of 2161, i.e. 1.2%). The transformation flips the sign of the $a_0$ shell and leaves the others unchanged according to the parity of $\sqrt{k}$, converting the antiphase background into a ferromagnetic one. In the 3600-atom cell this changes $C(a_0)$ from −0.52 to +0.49.

**Correlation.** With $w_i$ the rotation vector of octahedron $i$ and $\delta w_i = w_i - \langle w \rangle$ its deviation from the frame mean, we define the shell-resolved correlation

$$\mathrm{C}(\mathrm{r}) = \left\langle \delta w_i \cdot \delta w_j \right\rangle_{\text{shell}} / \left\langle |\delta w|^2 \right\rangle$$

and average over configurations. **Centring is essential**: without it the denominator is not the variance of the field and the resulting $\xi$ drifts monotonically with cell size, which is how the artefact in earlier analyses of these trajectories arose. Shells are assigned by matching the measured Pb–Pb distances to the pseudo-cubic sequence $a_0$, $\sqrt{2}a_0$, $\sqrt{3}a_0$, $2a_0$, …, with $a_0$ taken from the first peak (6.33 Å in the 320-atom cell, 6.40 Å in the 3600-atom cell). Pair counts are reported for each shell so that deviations from ideal coordination can be assessed.

**Error estimate.** The uncertainty on $\xi$ is taken from the spread between independently fitted frames, not from the covariance matrix of a single fit. In the 3600-atom run the two differ by a factor of five (0.60 versus 0.11 Å), and it is the former that reflects the genuine configuration-to-configuration variation.

**Local geometry.** X-B-X, Pb-I-Pb and I-Pb-I angles are computed for every octahedron in every configuration; these provide the rigidity and bending statistics used in criterion (i).

# 4. Results

## 4.1 Criterion (i) — Rigidity separation

If the octahedron were soft, tilting strain could be absorbed internally. We find the opposite. Across all configurations:

| quantity | value | ideal | deviation |
| --- | --- | --- | --- |
| X-B-X (intra-octahedral) | $90.006^\circ \pm 0.043^\circ$ | $90^\circ$ | $0.043^\circ$ |
| Pb-I-Pb (corner) | $153.73^\circ \pm 4.61^\circ$ | $180^\circ$ | $\mathbf{26.27}^\circ$ |
| I-Pb-I (trans) | $175.94^\circ \pm 2.86^\circ$ | $180^\circ$ | $4.06^\circ$ |

The angular spread inside the octahedron is $\sigma(\text{X-B-X})/\sigma(\text{Pb-I-Pb})=9.4\times10^{-3}$. Invoking equipartition, $1/2\,K\sigma^2 = 1/2\,\mathrm{k_B}T$, the stiffness ratio is $\mathrm{K_{intra}}/\mathrm{K_{bend}} \approx \left(\sigma_{\mathrm{bend}}/\sigma_{\mathrm{intra}}\right)^2 \approx 9\times10^3$. Rigid-unit-mode behaviour therefore holds to $10^{-2}$ in angle: the octahedra are effectively undeformable and the bending of the shared corner is the only available strain outlet (Fig. 1a,b).

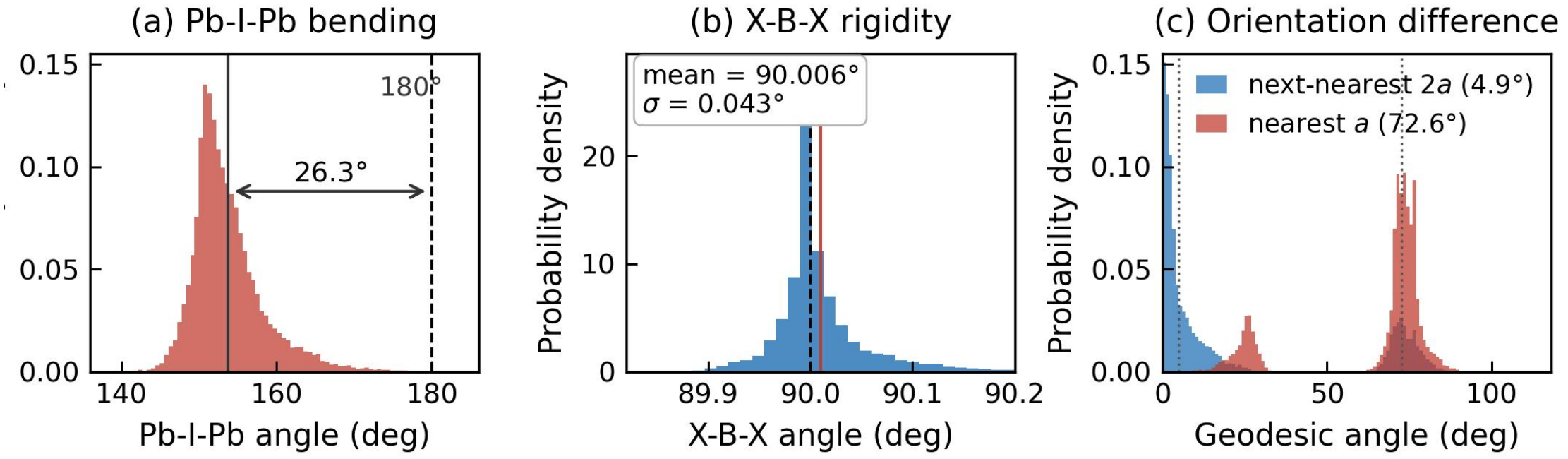

**Fig. 1** Geometric character of the frustrated tilt state in $\gamma$-$CsPbI_3$ (320 atoms, 201 configurations). (a) Pb–I–Pb angle; mean $153.73^\circ$, i.e. a corner bending of $26.27^\circ$ from linear. (b) X–B–X angle; mean $90.006^\circ$, standard deviation $0.043^\circ$, giving $\sigma(\text{X-B-X})/\sigma(\text{Pb-I-Pb})=9.4\times10^{-3}$ and $\mathrm{K_{intra}}/\mathrm{K_{bend}}\approx1\times10^4$. (c) Geodesic angle between the orientations of neighbouring (6.33 Å) and next-nearest (12.65 Å) octahedra: median $72.6^\circ$ and $4.9^\circ$ respectively, the real-space signature of an $a^-a^-c^0$ pattern.

The per-site tilt relative to the frame mean is $37.9^\circ$ in magnitude, with root-mean-square components $\varphi_z = 35.6^\circ$, $\varphi_x = 9.2^\circ$ and $\varphi_y = 9.1^\circ$. Against the bending-free bound of $7.2^\circ$ this is a factor of five, so bending is unavoidable. The decisive question is how much bending, and the answer depends on the sign pattern.

In-phase neighbours add their vertex displacements, giving a mismatch first order in the tilt angle, $|\Delta| = 4d\sin(\varphi/2)\sin\alpha$. Antiphase neighbours partially cancel, giving a second-order

mismatch, $|\Delta| = 4d \sin(\varphi/2)$. The distinction is numerically decisive. Feeding the measured tilt components into a rigid-octahedron framework and converting each bond mismatch into the bending it requires, $2\arctan(|\Delta|/2d)$, we obtain Table 1.

**Table 1** Bending required by three sign patterns, compared with the measured bending.

| sign pattern | required (median / P95) | measured (median / P95) | verdict |
| --- | --- | --- | --- |
| in phase (first order) | 62.9° / 64.3° | 27.3° / 31.9° | twice the capacity — unreachable |
| antiphase, one axis (second order) | 21.2° / 21.2° | 27.3° / 31.9° | within capacity — reachable |
| antiphase, two axes (second order) | 21.2° / 22.3° | 27.3° / 31.9° | within capacity — reachable |

The in-phase pattern would need $64^\circ$ of bending, twice what the lattice provides; the antiphase pattern needs $21-22^\circ$, and the measured $27.3^\circ$ lies just above that geometric floor, the excess of about $5^\circ$ being thermal. **The measured bending is the amount required to accommodate the measured tilt — neither more nor less.** Had the tilt been in phase, the bending would be $64^\circ$, twice the observed value; had there been no tilt, it would vanish, whereas $27^\circ$ is measured. This is a non-trivial consistency check that involves no fitted parameter.

The entries are computed with $a = 2d = 6.34\,\text{Å}$ as reference; varying a over the plausible range 6.29–6.40 Å shifts every entry by less than $2^\circ$ and changes none of the verdicts.

The same quantity fixes the energy scale. With $\mathrm{E}_{\mathrm{def}} \sim 1/2\,\mathrm{K}_{\mathrm{bend}}(\Delta\theta)^2$ evaluated at the geometric floor $\Delta\theta \approx 22^\circ$, the defect formation energy falls in the $10^1$ meV/f.u. range, consistent with the gap found under criterion (iv). Two independent criteria thus close through a single force constant. The full scaling of the required bending with tilt angle, together with the feasibility region in the $(\varphi_z, \varphi_x)$ plane, is shown in Supplementary Fig. 2(a,b).

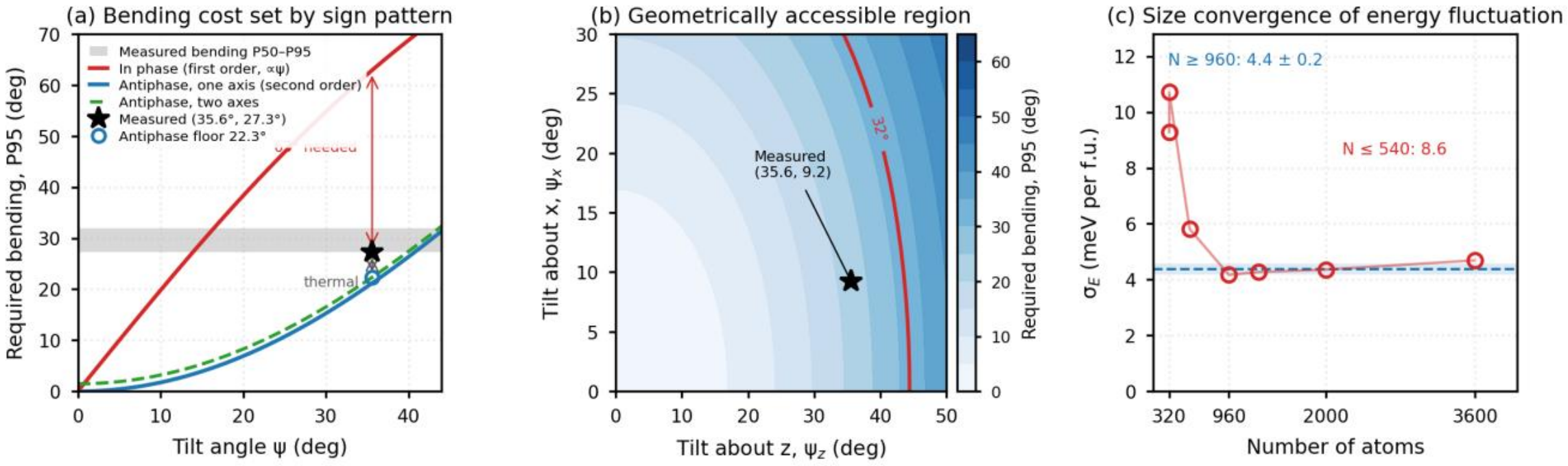

**Fig. 2** Geometric criterion and the size threshold. (a) Bending required by the corner-sharing constraint as a function of tilt angle, for three sign patterns: in phase, antiphase about one axis and antiphase about two axes. The grey band spans the measured bending from median to 95th percentile ($27.3^\circ - 31.9^\circ$). The star marks the measured state ($\varphi=35.6^\circ$, bending $27.3^\circ$); the open circle marks the antiphase geometric floor of $22.3^\circ$. The in-phase pattern would need $64^\circ$ at the measured tilt, twice the available capacity. (b) Geometrically accessible region in the ($\varphi_z, \varphi_x$) plane: colour denotes the required bending at 95th percentile, the red contour is the measured capacity of $31.9^\circ$, and tilt combinations to its right are inaccessible. The measured state (35.6, 9.2) lies inside the boundary, close to it. (c) Size convergence of the energy fluctuation at 450 K: standard deviation of the instantaneous potential energy per formula unit from trajectories of 1751 frames at each cell size (two 320-atom runs, NVT and NPT; 540, 960, 1276, 1998 and 3596 atoms). Cells of 960 atoms and above give 4.4±0.2 meV/f.u. (dashed line and shaded band); cells of 540 atoms and below give 8.6 meV/f.u., an overestimate of 97%.

## 4.2 Criterion (ii) — Antiphase ground state

Because the constraint cannot be satisfied exactly, the physically relevant question is which pattern minimises the mismatch. The measured shell radii (6.33, 8.97, 11.02, 12.65, 14.94, 17.90 Å) map onto $a_0$, $\sqrt{2}a_0$, $\sqrt{3}a_0$, $2a_0$, a mixed shell and $2\sqrt{2}a_0$ with $a_0 = 6.33$ Å, confirming that the local coordination is pseudo-cubic and that shell assignment is unambiguous.

| **shell** | $a_0$ | $\sqrt{2}a_0$ | $\sqrt{3}a_0$ | $2a_0$ | **mixed** | $2\sqrt{2}a_0$ |
| --- | --- | --- | --- | --- | --- | --- |
| $r$ (Å) | 6.33 | 8.97 | 11.02 | 12.65 | 14.94 | 17.90 |
| $C(r)$ | **−0.59** | +0.25 | −0.03 | **+0.56** | −0.13 | +0.05 |
| standard error | 0.01 | 0.02 | 0.02 | 0.02 | 0.005 | 0.04 |
| pairs | 192 | 352 | 192 | 96 | 736 | 64 |

The sign reversal between $a_0$ and $2a_0$ corresponds to superlattice intensity at the $1/2(hkl)$ positions of the pseudo-cubic reciprocal lattice, the real-space signature of an $a^-a^-c^0$-type tilt pattern. The positive value at $\sqrt{2}a_0$ is a secondary feature of the same pattern and carries no defect information; the defect signal resides in the energy dependence of the amplitude, discussed under criterion (iii).

The nearest-neighbour correlation is therefore antiferromagnetic in the tilt variable. Applying the staggered gauge transformation $w_i \rightarrow \left(-1\right)^{(i+j+k)\cdot w_i}$ flips its sign to +0.59, so that the system appears as a strongly correlated ferromagnetic order-parameter field with stiffness $\mathrm{J}_{\mathrm{eff}} \gg \mathrm{k}_{\mathrm{B}} \cdot \mathrm{T}$. This is the standard device used for frustrated magnets and spin ice, and it changes the question being asked: frustration does not appear as a loss of order but as a defect population on top of an ordered background.

## 4.3 Criterion (iii) — Defect-mediated cutoff

Three competing pictures predict distinguishable energy dependence. (a) A single ordered domain gives no energy dependence at any $r$. (b) Isotropic disorder attenuates all shells in proportion. (c) A dilute population of defects leaves the constraint-locked short-range antiferromagnetic correlation intact while cutting the mid-range coherence, so that $C(2a_0)$ decays faster than $C(a_0)$.

Splitting the 201 configurations into tertiles of instantaneous potential energy (boundaries 15.2 and 22.0 meV per formula unit):

| energy group | $n$ | $C(a_0)$ | $C(2a_0)$ |
| --- | --- | --- | --- |
| low (< 15 meV/f.u.) | 66 | −0.628 | **0.806** |
| middle | 68 | −0.604 | **0.515** |
| high (> 22 meV/f.u.) | 67 | −0.539 | **0.353** |

The nearest-neighbour correlation changes by 14%, the $2a_0$ correlation by 57% — a factor of four in relative amplitude change. Both numbers are relative changes computed within the same folded pair set, so they do not depend on the shell multiplicities. Checked on the 3600-atom trajectory, where the shells are complete (6/12/8/6 neighbours per octahedron and $L/2=27$ Å): over 146 equilibrated frames the same split gives $C(a_0)$ from −0.533 to −0.514 (change 3.6%) and $C(2a_0)$ from 0.283 to 0.253 (change 10.8%, Welch $t \approx 5.7$). The direction is the same — $2a_0$ decays more than $a_0$ — but the amplitude is smaller, because the energy span of that run is only 12.8 meV/f.u. (tertiles at 2.44 and 4.10) against 34.9 meV/f.u. here. Pictures (a) and (b) are both excluded; only (c) survives. The physical content is that the corner constraint locks the short-range antiphase pattern against thermal excitation, while the medium-range coherence is progressively cut by a population of defects whose density rises with potential energy.

Two boundaries of this criterion must be stated. First, no correlation length is extracted from this cell: with a minimum cell dimension of 17.9 Å the reliable range of pair distances is bounded by the minimum-image convention, and $\xi \leq L/4 = 4.5$ Å falls below the physical floor set by the nearest-neighbour spacing $a_0 \approx 6.3$ Å. The length is measured instead on a 3600-atom trajectory (criterion (v) below). Second, the potential energy is an instantaneous quantity, not a temperature, so the result establishes that configurational excitation cuts mid-range coherence but is not a measurement of $\xi(T)$; a direct test is provided separately by the 100 K and 450 K runs of the same 1280-atom cell, where $\sigma_{\mathrm{E}}$ rises by a factor of 5.5.

Beyond these boundaries, an independent piece of evidence supports the underlying premise that the configurational degree of freedom is thermally excited. For the same 1280-atom cell, the standard deviation of the instantaneous potential energy is 0.78 meV/f.u. at 100 K and 4.27 meV/f.u. at 450 K, a fivefold increase (Fig. 2c). One trend is along the temperature axis, the other along the energy axis, and they agree.

## 4.4 Criterion (iv) — Formation-energy spectrum

A single harmonic basin produces a near-Gaussian distribution of instantaneous energies. A defect picture instead produces a ground-state multiplet, a gap, and a continuum of defect-containing configurations. The measured density of states (Fig. 3) shows the latter: the lowest 1 meV/f.u. is densely populated by the ground multiplet and its small distortions, the range 1–10 meV/f.u. is nearly empty, and a continuum follows. The total span over 2001 configurations is 2.236 eV per cell, i.e. 34.9 meV per formula unit, with a standard deviation of 8.7 meV/f.u.; the gap is of order 10 meV/f.u.

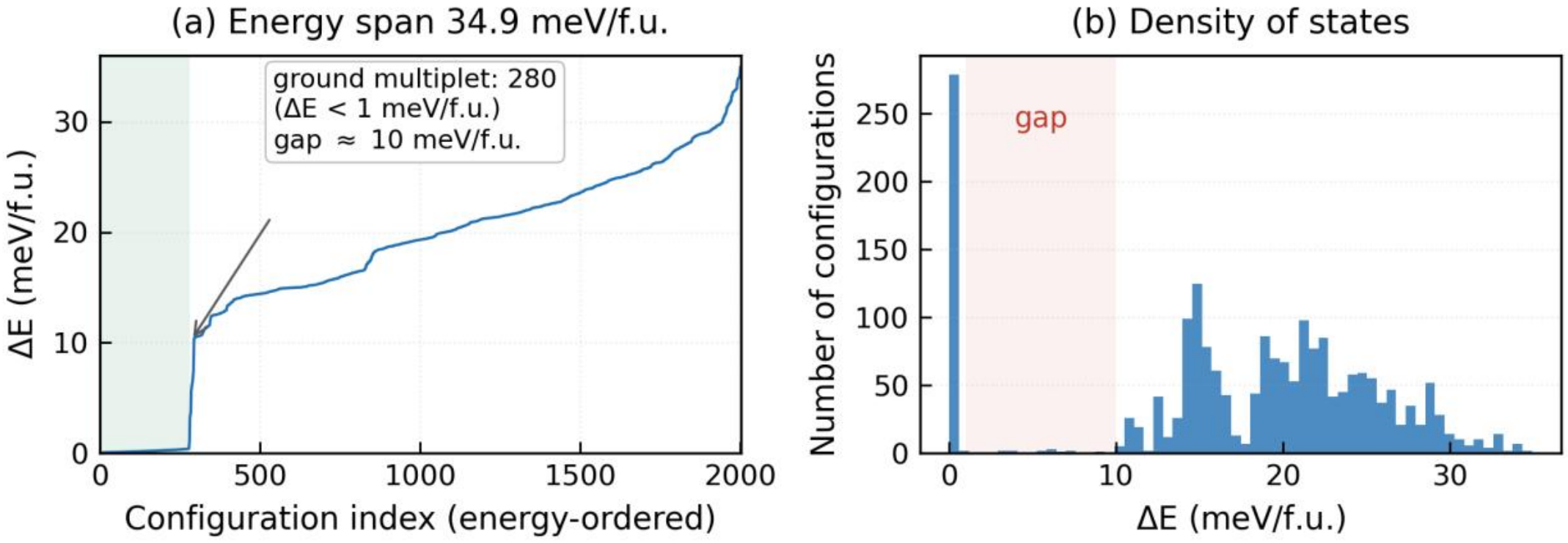

**Fig. 3** Formation-energy spectrum. (a) Energy of the 2001 retained configurations relative to the lowest, ordered by energy; the span is 34.9 meV per formula unit. (b) Density of states: a densely populated ground multiplet below 1 meV/f.u., a near-empty interval between 1 and 10 meV/f.u., and a continuum above. A single harmonic basin would give a near-Gaussian unimodal distribution instead. The gap of order 10 meV/f.u. agrees with $1/2 \mathrm{K}_{\mathrm{bend}} (\Delta\theta)^2$ estimated from the bending statistics.

This value is consistent with the estimate obtained independently from criterion (i): with a bending energy $\mathrm{E}_{\mathrm{def}} \sim 1/2 \mathrm{K}_{\mathrm{bend}} (\Delta\theta)^2$ at $\Delta\theta = 29^\circ$, the defect formation energy falls in the $10^1$ meV/f.u. range. Two independent criteria thus close through a single force constant.

## 4.5 Criterion (v) — Correlation length

The 320-atom cell is too small for a measurement: its shortest edge (17.9 Å on average) limits trusted pair distances to $L/4=4.5$ Å, below the physical floor set by the nearest-neighbour spacing $a_0 \approx 6.3$ Å. We therefore analysed a 3600-atom NPT trajectory of $\gamma$-$CsPbI_3$ (720 formula units, box 54.0×54.0×63.6 Å, 28 frames). Orientations are obtained by global least-squares inversion and transformed by the staggered gauge $w_i \rightarrow (-1)^{(i+j+k) \cdot w_i}$. The shell-resolved correlation $C'(r)$ of the transformed field (Fig. 4a) starts at $C'(a_0=6.40\ \text{Å}) =0.49$, crosses zero near $\sqrt{3}a_0$ (11.1 Å), and rises again to 0.243 at $2a_0$ (12.8 Å). A three-shell exponential fit gives $\xi = 4.1$ Å; per-frame fits (Fig. 4b) give a median $\xi = 5.6 \pm 0.6$ Å = $(0.88 \pm 0.09)a_0$, where 0.6 Å is the frame-to-frame standard deviation. The first and second halves of the trajectory give 5.57 and 5.65 Å. The mean-square displacement saturates at 0.63 $\text{Å}^2$ (Lindemann ratio 0.125), confirming the solid state. The correlation length is therefore about one lattice constant, and $C'(r)$ is not a single exponential: it is a superposition of a short-range decay and a periodic modulation — the two-component picture that criterion (iii) implied.

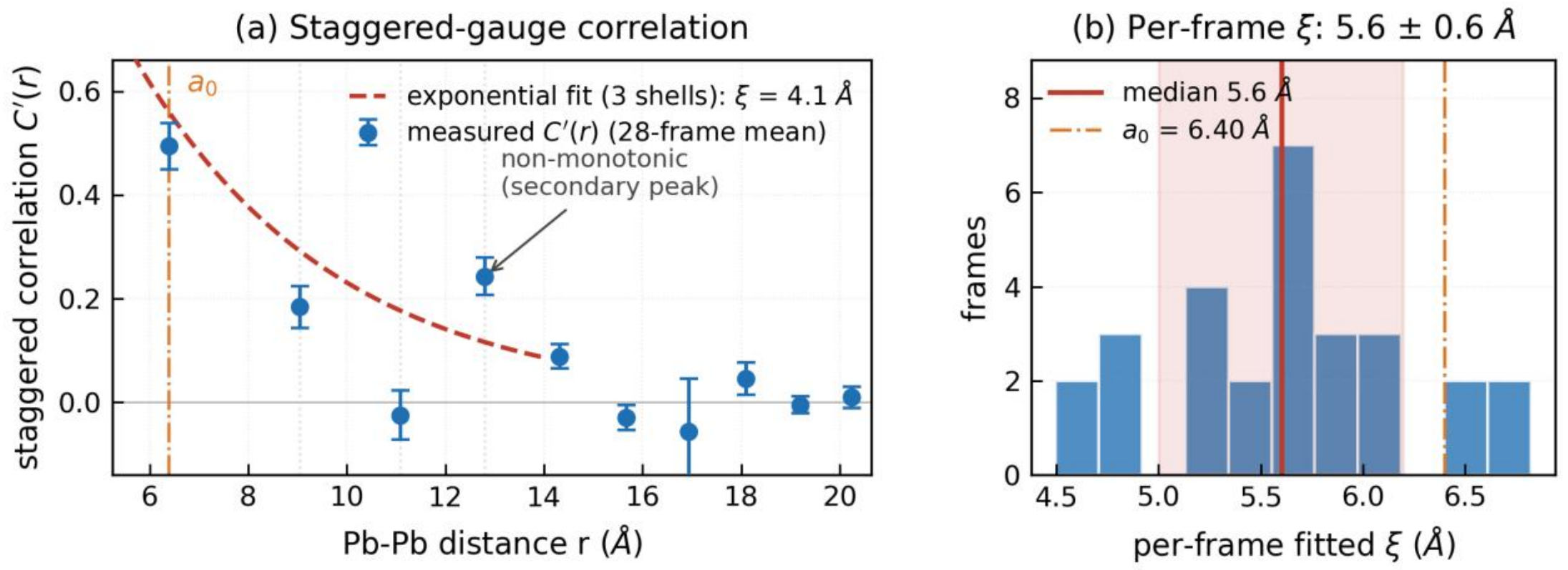

**Fig. 4** Correlation length measured on a 3600-atom trajectory. (a) Staggered-gauge correlation $C'(r)$ of the tilt field, averaged over 28 frames (error bars: frame-to-frame standard deviation). $C'(a_0) = 0.49$, a zero near $\sqrt{3}a_0$ (11.1 Å), and a return to 0.243 at $2a_0$ (12.8 Å) that is positive in all 28 frames. The dashed red curve is an exponential fit over the first three shells ($\xi=4.1$ Å); the dotted lines mark $\sqrt{k} \cdot a_0$; the dash-dot line is $a_0 = 6.40$ Å. (b) Distribution of $\xi$ from per-frame fits: median 5.6 Å, frame-to-frame standard deviation 0.60 Å (shaded band).

## Topological class of the constraint manifold

The single-bond constraint defines the manifold $\mathrm{M}_1 = \left(\mathrm{Q} \in \mathrm{SO}(3) : (\mathrm{Q} \cdot \vec{e}) \cdot \vec{e} = c\right)$, with $c = a/(2d)$. In ZYZ Euler angles $(\mathrm{Q} \cdot \vec{e}_z) \cdot \vec{e}_z = \cos\beta$, so $\mathrm{M}_1 \cong \mathrm{T}^2$ and $\pi_1(\mathrm{M}_1) = \mathrm{Z} \oplus \mathrm{Z}$, with $\pi_0 = \pi_2 = 0$. Imposing the three axis constraints simultaneously reduces the solution set to four isolated orientations (tilt about a body diagonal). Under the mod-2 reduction $(n, m) \mapsto n + m$ (mod 2) the two integer charges collapse to a single $\mathrm{Z}_2$ invariant. Two parameter-free consequences follow: (i) defects in the single-bond manifold carry integer charge $(n, m)$, antidefects exist, the interaction is logarithmic or Coulomb-like, and $\xi(T)$ diverges in BKT form[25]; (ii) net charge conservation forces pairwise creation, so the apparent activation energy equals the single-defect formation energy. Four limitations qualify this result: $\mathrm{M}_1$ is the single-bond submanifold rather than the full order-parameter space; using it for defect classification assumes that bending broadens $M_1$ without changing its topology (this can be tested — a bimodal bending distribution would reduce $Z \oplus Z$ to $Z_2$); the uniaxial violation $(2d - a)/a \approx 0.8\%$ is independent of the tilt angle; and the four-solution set $M_3$ does not coincide with the Glazer axes, so it is not claimed as their topological origin.

## 5 Discussion

**What has and has not been shown.** Five criteria have been tested, and their combination is what carries the argument. Criterion (i) fixes the strain outlet; criterion (ii) identifies the ordered background; criterion (iii) shows that the background survives while mid-range coherence is cut, with a selectivity that excludes both a single domain and isotropic disorder; criterion (iv) fixes the energy scale and closes the loop with (i). Taken individually each observation admits an alternative reading; taken together they admit only a frustrated antiphase background decorated by proliferating defects.

**Topological class.** This has already been given in Section 4 and is not repeated here.

**Outlook.** Two measurements would convert this evidence into a quantitative theory: the defect spectrum (formation energies, degeneracies, elastic fields) from the 3600–8960-atom cells, and the residual configurational entropy obtained by counting defect configurations, for comparison with the Pauling entropy of ice. The last is the point at which the structural picture becomes thermodynamic: if the residual entropy contributes of order 10 meV/f.u. to the free-energy difference between the perovskite and non-perovskite phases, the frustrating degree of freedom is not a curiosity but a determinant of phase stability.

A further point deserves emphasis. Canonical frustrated systems — spin ice, frustrated magnets — have energy scales of order 1 K and parameters that cannot be tuned independently. The perovskite tilt system has an energy scale of tens of meV, hence thermally accessible at room temperature, and its frustration strength is set by the lattice ratio $a/d$, which strain and composition vary continuously. It therefore offers a frustrated platform in which the general predictions of the field — residual entropy, scaling, defect-mediated transitions — can be tested with a continuously tunable control parameter and with first-principles accuracy.

# 6 Conclusions

Octahedral tilting in halide perovskites is not a set of independent instabilities but a geometrically frustrated problem: the corner-sharing constraint is locally satisfiable and globally unsatisfiable, so that the tilt field must relieve the frustration through defects. In a 320-atom trajectory of $\gamma$-$CsPbI_3$ we find the four signatures this requires — rigid octahedra with flexible corners, an effective tilt five times the rigid-corner bound, an $a^-a^-c^0$ antiphase ground state, and a mid-range correlation that is cut by a defect population while the nearest-neighbour antiphase correlation is not. The defect population grows with potential energy, and the energy spectrum shows a formation-energy gap of order 10 meV per formula unit.

# Acknowledgements

This work was supported by the Youth Innovation Team Research Program of Shaanxi Provincial Department of Education (Grant No. 24JP009), the National Natural Science Foundation of China (Grant No. 51902005) and the Innovation Talents Promotion Program of Shaanxi Province (Grant No. 2021KJXX-49). All computational work in this study was conducted at Baoji University of Arts and Sciences.